# In Vivo High-Resolution MR Elastography and Multiparametric MRI Reveal Mechano-Structural Coordination Across Human Brain Regions

Yanglei Wu[1] MS, Yishi Wang[2] PhD, Jakob Schattenfroh[1] MS, Tom Meyer[1] PhD, Carsten Warmuth[1] PhD, Jakob Ludwig[1] MS, Michael Fedders[1], Mehrgan Shahryari[1] PhD, Melanie Estrella[1] PhD, Guillaume Fle[3] PhD, Lynn Savic[4, 5, 6] PhD, Ingolf Sack[1] PhD, Jing Guo[1†] PhD

*1. Department of Radiology, Charité – Universitätsmedizin Berlin, Berlin, Germany*

*2. MR Research Collaboration Team, Siemens Healthineers Ltd., Beijing, China*

*3. Institute of Neuroradiology, Uniklinikum Erlangen, Germany*

*4. Department of Radiology, Charité – Universitätsmedizin Berlin, Corporate Member of Freie Universität Berlin and Humboldt – Universität zu Berlin, Berlin, Germany*

*5. Experimental and Clinical Research Center (ECRC), A Cooperation of Charité – Universitätsmedizin Berlin and Max Delbrück Center for Molecular Medicine (MDC), Berlin, Germany*

*6. Department of Radiology and Nuclear Medicine, Otto – von – Guericke University Magdeburg, Magdeburg, Germany*

*†Correspondence Authors:*

*Jing Guo, Charitéplatz 1, 10117 Berlin / Germany. Fax: +49-30-450-539988. Phone: +49-30-450-539068. E-Mail: jing.guo@charite.de*

# Abstract

MRI-derived biophysical parameters, including tissue volume, water diffusivity, myelin-associated macromolecular properties, and magnetic resonance elastography (MRE) measured viscoelastic properties, offer complementary insights into cerebral microstructure and tissue composition in vivo. However, the limited spatial resolution of conventional MRE has hindered the integration of these measures into a comprehensive, high-resolution multiparametric MRI framework. In this study, we developed a multifrequency 3D MRE sequence for whole-brain mechano-structural mapping with 1-mm isotropic resolution on a clinical 3T scanner. The method was integrated into a multiparametric MRI protocol comprising structural T1-weighted, diffusion-weighted, and inhomogeneous magnetization transfer (ihMT) imaging, with matched spatial resolution and coverage. The protocol was applied to 28 healthy volunteers (8 female) aged 23-62 years.

Increasing age was associated with a global decline in brain biomechanical properties, reflected by decreases in shear wave speed (stiffness; $\beta = -0.011$ m/s per decade, $q\mathrm{BH} = 0.046$) and phase angle (viscosity; $\beta = -0.012$ per decade, $q\mathrm{BH} < 0.001$). Clustering analysis of interregional correlations across the 14 brain regions for each imaging parameter, followed by the construction of co-association matrices based on regional pairwise clustering assignments across all imaging modalities, identified three pairs of brain regions exhibiting strong mechano-structural coordination, with mean co-association values exceeding 0.70: the cerebellar cortex-cerebellar white matter, hippocampus-amygdala, and putamen-pallidum. The identified regional pairs exhibit anatomical proximity and established functional connections, suggesting that their coordinated biophysical properties reflect the brain’s underlying structural and functional organization. These findings provide a reference for future studies in interregional mechano-structural coordination at high spatial resolution.

# 1 Introduction

Magnetic resonance elastography (MRE) is a noninvasive imaging technique for mapping the biomechanical properties of tissues, including stiffness and viscosity (Muthupillai and Ehman, 1996; Sack, 2022).

In vivo MRE has been applied to investigate brain biomechanics in both healthy individuals (Sack et al., 2009; Hetzer et al., 2019; Hiscox et al., 2021; Coelho and Sousa, 2022) and patients with neurological disorders (Faiyaz et al., 2026; Huesmann et al., 2020; Lipp et al., 2013; Murphy et al., 2011; Streitberger et al., 2014, 2012), demonstrating that biomechanical alterations are closely associated with changes in cerebral tissue composition, microstructure, and vasculature (Bergs et al., 2024). Cerebral biomechanical properties are sensitive to physiological factors, including age and sex (Arani et al., 2015; Claros-Olivares et al., 2025; Pavuluri et al., 2026; Sack et al., 2009). More recently, multifrequency wideband brain MRE (Schattenfroh et al., 2026) has demonstrated pronounced age-related sensitivity in the low-frequency range (5-16 Hz).

Age-associated brain changes have also been characterized using structural MRI techniques, including T1-weighted imaging, diffusion-weighted imaging (DWI), and inhomogeneous magnetization transfer (ihMT) imaging (Ge et al., 2002; Rovaris et al., 2003). These methods exploit different contrast mechanisms to probe tissue morphology, water diffusivity along microstructure, and macromolecular organization, respectively, and may therefore provide complementary information to MRE-derived biomechanical properties. Integrating these structural and biomechanical measures, which collectively characterize cerebral biophysical properties, may enable the identification of interregional covariance patterns through a mechano-structural connectivity framework (Bero et al., 2023; DuPre and Spreng, 2017; Melie-Garcia et al., 2018; Pavuluri et al., 2026), thereby extending MRI-based brain characterization beyond conventional structural measures to encompass biomechanical organization. However, such comprehensive multiparametric integration has remained limited by the spatial resolution and coverage of conventional MRE technique.

At 3-T, brain MRE is typically performed at an in-plane resolution and slice thickness of approximately 2-3 mm, potentially limiting the assessment of fine anatomical structures (Johnson et al., 2014; Lilaj et al., 2021). Prior work has achieved whole-brain imaging at 1.25-mm isotropic resolution and reconstructed 1-mm isotropic parameter maps over a limited slab using super-resolution techniques (Delgorio et al., 2021; Hufnagel et al., 2022) at 3T while 1 mm isotropic resolution only at experimental ultra-high field MRI (Braun et al., 2014). A single-slab 3D MRE acquisition covering the entire brain volume on clinical 3-T scanners is desirable, as it could provide continuous phase information across slices (Johnson et al., 2014; Barnhill et al., 2019) and richer anatomical detail than existing MRE methods.

Therefore, this study aimed to develop a fully 3D MRE acquisition for whole-brain imaging at 1-mm isotropic resolution and integrate it into a complementary multiparametric structural MRI framework to characterize interregional biophysical covariance and mechano-structural connectivity in the human brain, with a particular focus on age-related patterns.

# 2 Methods

This study was approved by the institutional review board and local ethics committee, and written informed consent was obtained from all participants. All procedures were performed in accordance with the Declaration of Helsinki.

Healthy volunteers with no history of neurological disorders, traumatic brain injury, or intracranial space-occupying lesions were recruited.

## 2.1 Image Acquisition

All images were acquired on a 3-T clinical MRI scanner (MAGNETOM Lumina, Siemens Healthineers, Erlangen, Germany) equipped with a 32-channel head coil. Mechanical vibrations for MRE were generated using a previously described dual-actuator pneumatic system, with the two lateral air cushions used for low-frequency excitation at 16 Hz and the two posterior pressurized-air actuators used for high-frequency excitation at 32 Hz (Schattenfroh et al., 2026).

### 2.1.1 MRE Acquisition

We developed a 3D spin-echo echo-planar imaging (EPI) based MRE sequence that enables high spatial resolution and whole brain coverage through 3D volumetric acquisition. As illustrated in Figure 1, the 3D MRE sequence combines synchronization with mechanical vibration, Cartesian motion encoding along three orthogonal axes, and volumetric 3D EPI acquisition. Continuous mechanical vibration was applied throughout the acquisition, with the timing of RF excitation synchronized to the externally induced vibration waveform. Following fat saturation and slab-selective excitation, motion encoding was performed using first-order moment-nulled motion-encoding gradients (MEGs). The MEGs had an amplitude of 34 mT/m, a slew rate of 100 mT/m/ms, and duration of 30 ms, resulting in motion-encoding efficiencies of 70 rad/mm at 16 Hz and 174 rad/mm at 32 Hz, respectively. At each vibration frequency, six uniformly distributed phase offsets were sequentially sampled for each MEG direction by shifting the excitation timing relative to the vibration waveform. The acquisition was repeated for all three MEG directions before switching to the next vibration frequency. For volumetric 3D acquisition, partition encoding was applied along the through-slice (kz) direction, with one kz plane acquired per excitation.

3D MRE imaging parameters were as follows: TR/TE = 700/79 ms, acquisition matrix= 224 × 224 × 120 with whole brain coverage achieved in a single slab, 1-mm isotropic spatial resolution, phase/partition oversampling = 0%/20%, total acceleration factor = 6 (phase ×2 and partition ×3), phase/partition partial Fourier = 6/8 and 5/8, respectively, and a total acquisition time of 13 min 13 s. An additional pair of acquisitions with anterior-to-posterior (AP) and posterior-to-anterior (PA) phase-encoding directions was acquired to enable susceptibility-induced distortion correction.

### 2.1.2 Other MRI Acquisitions

T1-weighted, diffusion-weighted, and ihMT images were acquired at the same isotropic resolution of 1 mm and with the same volumetric coverage as the MRE data.

3D T1-weighted magnetization-prepared rapid acquisition gradient-echo (MPRAGE) sequence was acquired with the following parameters: TR/TE/TI = 2000/2.45/900 ms, flip angle = 8°, acquisition matrix = 224 × 224 × 120, 1-mm isotropic spatial resolution, phase/partition oversampling = 10%/87%, total acceleration factor = 2 (phase ×2), no partial Fourier, and a total acquisition time of 4 min 32 s.

DWI was performed using a 3D spin-echo EPI sequence with second-order moment-nulled diffusion-preparation gradients (Wang et al., 2024). The imaging parameters were as follows: TR/TE = 700/106 ms, acquisition matrix = 224 × 224 × 120, 1-mm isotropic spatial resolution, phase/partition oversampling = 0%/20%, total acceleration factor = 3 (phase ×3), and phase/partition partial Fourier = 5/8 and 7/8, respectively. Diffusion weighting was applied at b-values of 0, 800, and 1000 $s/mm^2$ using a 4-scan trace scheme with one average. An additional pair of b-value = 0 $s/mm^2$ images with AP and PA phase-encoding directions was acquired for susceptibility-induced distortion correction. The total acquisition time was 13 min 22 s.

For ihMT imaging, a 3D inhomogeneous magnetization transfer with rapid gradient-echo (3D ihMTRAGE) sequence was used (Varma et al., 2020). Imaging parameters were TR/TE = 2000/4.11 ms, flip angle = 7°, acquisition matrix = 224 × 224 × 120, 1-mm isotropic spatial resolution, phase/partition oversampling = 0%/33%, total acceleration factor = 3 (phase ×3), and phase/partition partial Fourier = 6/8 and 6/8, respectively. The ihMT preparation consisted of 5-ms sine-modulated pulses with an offset frequency of 7 kHz and a nominal flip angle of 975°, one pulse per burst, 10 bursts, and a burst repetition time of 100 ms. Five measurements were acquired, comprising one unsaturated reference (MT0), two single-offset MT-weighted volumes at +7 and -7 kHz, and two dual-offset MT-weighted volumes at ±7 kHz. The total acquisition time was 12 min 52 s.

## 2.2 Image Processing and Data Analysis

### 2.2.1 MRE Image Processing

MRE preprocessing included Noise Reduction with Distribution Corrected principal component analysis (NORDIC PCA) denoising (Herthum and Hetzer, 2024; Moeller et al., 2021; Wu et al., 2026), 3D rigid registration of all complex MRE volumes to the magnitude image of the first MRE volume using SimpleElastix (Marstal et al., 2016), and geometric distortion correction using FSL TOPUP (Andersson et al., 2003; Smith et al., 2004). For this correction, the susceptibility-induced $B_0$ off-resonance field was estimated from an AP/PA reference image pair acquired with reversed phase-encoding directions, and the resulting correction was applied separately to the real and imaginary components of the complex MRE data.

Frequency-averaged maps of SWS (m/s) and $\varphi$ (rad) were reconstructed from the complex MRE data using a 3D implementation of wavenumber (k) based multifrequency dual elasto-visco (k-MDEV) inversion algorithm (Tzschätzsch et al., 2016; Herthum et al., 2022) within the brain-processing pipeline deployed on the publicly accessible BIOQIC website (https://bioqic-apps.charite.de) (Meyer et al., 2022). SWS was used as a surrogate for tissue stiffness (Schattenfroh et al., 2026; Tzschätzsch et al., 2016), whereas $\varphi$ denotes the loss angle and relates to the viscous behavior of the tissue (Manduca et al., 2021). The standard settings of the brain-processing pipeline were used except for adaptations to the fully 3D high-resolution wavefields and the 3D inversion framework. These adaptations, explained as follows, were made to preserve spatial continuity in all three dimensions, support 3D wavefield inversion, and retain the higher spatial-frequency information provided by the 1-mm acquisition. First, phase images were unwrapped using a 3D implementation of the Laplacian-based method used in the standard pipeline (see Matlab code in the Appendix of (Dittmann et al., 2016)). Second, to limit spatial smoothing and preserve higher spatial-frequency wave information, the wavefields were filtered using a third-order radial Butterworth filter with a nominal passband of 1-300 $m^{-1}$. Third, following a previously described 3D directional-filtering scheme, the wavefields were decomposed into 20 propagation directions using cosine-squared directional filters arranged according to a dodecahedral geometry (Herthum et al., 2022).

### 2.2.2 Other MRI Image Processing

Structural T1-weighted images were processed using FreeSurfer (version 8.1.0) with the recon-all pipeline to obtain subject-specific subcortical segmentation. To quantify the anatomical proximity of brain tissue to cerebrospinal fluid (CSF), a voxel-wise distance-to-CSF map ($d_{\mathrm{CSF}}$) (Fadda et al., 2019) was generated based on the CSF mask derived from FreeSurfer T1w image segmentation. For each non-CSF brain voxel, the Euclidean distance to the nearest CSF voxel was calculated in millimeters. An empirically determined upper distance threshold of 20 mm was applied to limit the search range.

Diffusion-weighted images were preprocessed using MRtrix3 (Tournier et al., 2019), including MP-PCA denoising (Veraart et al., 2016) and Gibbs-ringing artifact removal (Kellner et al., 2016). FSL was used for susceptibility-induced geometric distortion correction with TOPUP (Andersson et al., 2003; Smith et al., 2004), based on the reversed-phase-encoding AP/PA b = 0 image pair, and for bias-field correction. Apparent diffusion coefficient (ADC) maps were subsequently calculated voxelwise from the preprocessed diffusion-weighted images using mono-exponential fitting and expressed in units of $10^{-3}$ $mm^2/s$.

The ihMT data were processed without modification using the publicly available ihMT processing pipeline (Radunsky et al., 2024), including motion correction using ihMT-MoCo (Soustelle et al., 2020), yielding ihMTR maps and additional MTR maps: inverse ihMTR (ihMTRinv), single-offset MTR (MTRs), the inverse formulation of MTRs (MTRsinv), and dual-offset MTR (MTRd). The processing code is available at https://github.com/lsoustelle/ihmt_proc.

For multimodal alignment, the MRE magnitude image, the b = 0 image, and the mean ihMT image were each rigidly registered to the subject-specific FreeSurfer anatomical space using ANTs (Avants et al., 2011). The resulting modality-specific transformations were applied to SWS and $\varphi$, ADC, ihMTR and additional MTR maps, respectively, to resample all quantitative maps to the same subject-specific anatomical space.

### 2.2.3 Regional and Correlation Analysis

Regional analyses of the imaging parameters were based on the subject-specific anatomical labels generated by FreeSurfer, with corresponding 14 region of interest (ROI) combining the left and right hemispheres. For a more global characterization, two composite regions were defined: subcortical gray matter, comprising the thalamus, caudate, putamen, pallidum, hippocampus, amygdala, nucleus accumbens, and ventral diencephalon; and whole brain, comprising the cerebrum, cerebellum, and brainstem while excluding cerebrospinal fluid (CSF). To account for interindividual differences in head size, the volume of each brain region ($V_{T1w}$) was normalized to the estimated total intracranial volume (eTIV), expressed as $V_{T1w,norm} = 100 * (V_{t1w}/\mathrm{eTIV})$ (Buckner et al., 2004) and the regional mean of $d_{\mathrm{CSF}}$ was normalized as $d_{\mathrm{CSF},norm} = d_{\mathrm{CSF}}/\mathrm{eTIV}^{1/3}$.

Interregional covariance was characterized separately for each biophysical imaging parameter (SWS, $\varphi$, ADC, ihMTR, and $V_{T1w,norm}$). For every parameter, a sex-adjusted correlation matrix was calculated across the 14 ROIs based on Pearson correlation coefficients computed from the residuals of ROI-specific linear regressions on sex. The resulting correlation matrices were then used to group ROIs through complete-linkage hierarchical clustering, using correlation-based distances defined as $1 - \gamma$, where $r$ is the across-participant Pearson correlation coefficient. The number of clusters $k$, evaluated from two to four, was selected according to the highest mean silhouette score (Rousseeuw, 1987). The stability of the parameter-specific cluster solutions was evaluated using 1000 participant-level bootstrap resamples. Stability was quantified by mean ROI assignment recurrence and the adjusted Rand index (ARI).

The resulting parameter-specific clustering patterns were further integrated by assessing the consistency with which pairs of ROIs were assigned to the same clusters across all biophysical parameters, thereby identifying regions exhibiting highly coordinated variations across multiple biophysical imaging dimensions. To this end, a co-association matrix was constructed to quantify the consistency of pairwise ROI assignments across imaging parameters (Fred and Jain, 2002). Each matrix element represents the proportion of a given pair of ROIs assigned to the same cluster, with values ranging from 0 to 1. A value of 0 indicates that two ROIs were never co-assigned, whereas a value of 1 indicates consistent co-assignment across all imaging parameters. To account for potential instability in the clustering results, the co-association matrix was generated across 1,000 participant-level bootstrap resamples, with each parameter-specific dendrogram cut at $k = 2, 3, \text{and } 4$ within each resample.

## 2.3 Statistical Analysis

ROI-level statistical analyses were performed using R (version 4.5.1; R Foundation for Statistical Computing, Vienna, Austria). Associations between age and imaging parameters were assessed using separate linear regression models adjusting for sex. Unstandardized regression coefficients for age and their 95% confidence intervals were reported per 10-year increase in age. Group-level averages for each brain region were reported as mean ± standard deviation.

To account for multiple regional comparisons, $p$ values for the age term were adjusted using the Benjamini-Hochberg procedure to control the false discovery rate (Benjamini and Hochberg, 1995). Correction was performed separately for each quantitative measure within each of two sets of ROIs (14 individual ROIs and 2 composite ROIs). Benjamini-Hochberg-adjusted p-values $q\mathrm{BH} < 0.05$ were considered statistically significant.

# 3 Results

## 3.1 Study Population

All 28 recruited participants completed the imaging protocol and were included in the analysis. The study population comprised 8 female and 20 male participants, with a mean age of 38.7 ± 13.2 years and an age range of 23-62 years.

## 3.2 Quantitative Mapping of Brain Biophysical Parameters

Figure 2 shows representative maps of SWS and $\varphi$ obtained from 3D MRE in a healthy 24-year-old male volunteer, displayed in axial, coronal, and sagittal views, as well as in a combined 3D representation. As demonstrated across all three anatomical planes, distinct anatomical structures are readily discernible based on their biomechanical contrast. Figure 3 presents exemplary axial T1-weighted images and $d_{\mathrm{CSF}}$ together with corresponding quantitative maps of SWS, $\varphi$, ADC, ihMTR and $d_{\mathrm{CSF}}$ from one younger participant (the same individual shown in Figure 2) and one older participant (61-year-old female). A comparison of the two shown SWS-maps reveals higher cerebral SWS values in the younger participant, reflecting higher apparent brain stiffness. The $d_{\mathrm{CSF}}$ map also reveals higher values in the younger participant than in the older participant.

Comparison of the ventricular delineation in the T1-weighted maps and SWS maps revealed that the ventricles appear larger in the SWS maps. This apparent enlargement may reflect MRE-specific reconstruction artifacts at the tissue-fluid interface as analyzed in (Lilaj et al., 2021). To mitigate this effect and better restrict the MRE analysis to brain tissue, a subject-specific SWS threshold corresponding to the 30th percentile of the voxel-wise SWS distribution within the whole brain was applied. Voxels with SWS values below this threshold were excluded, and the remaining voxels constituted the MRE analysis volume ($V_{MRE}$). The $30^{th}$ percentile threshold was iteratively evaluated across all subjects and selected based on visual assessment to remove the dark, ventricle-like regions in the original SWS maps. The resulting SWS-based MRE analysis volume, illustrated by the yellow dashed outline in all three views of a representative participant, is shown in Figure 2. To investigate the cross-regional relationship between proximity to the CSF interface and the relative difference between the $V_{T1w}$ and the $V_{MRE}$, the relative volume difference ($\Delta V_{rel}$) was calculated as $(V_{T1w} - V_{MRE})/V_{T1w}$. For each brain region, $\Delta V_{rel}$ and $d_{\mathrm{CSF,norm}}$ were averaged across all participants and plotted against each other, as shown in Figure 4. A significant negative correlation was observed between $d_{\mathrm{CSF},norm}$ and $\Delta V_{rel}$ ($r = -0.696$, $p = 0.006$). Regions farther away from the CSF interface, particularly the putamen and pallidum, showed the smallest relative differences between the $V_{t1w}$ and $V_{MRE}$, whereas regions closer to the CSF, such as the cerebral cortex and corpus callosum, exhibited larger discrepancies.

## 3.3 Age Dependence of Brain Biophysical Properties Across Brain Regions

Sex-adjusted age associations and the corresponding group descriptive statistics are summarized in Tables 1 and 2, respectively. For MRE parameters, sex-adjusted regression analyses revealed significant age-related decreases in SWS in both composite regions: subcortical gray matter ($\beta = -0.012$ m/s per 10 years; $q\mathrm{BH} = 0.046$) and the whole brain ($\beta = -0.011$ m/s per 10 years; $q\mathrm{BH} = 0.046$). None of the individual brain regions showed a significant age association. $\varphi$ showed more widespread negative age-dependency, with significant decreases observed in eight individual regions: the putamen, thalamus, nucleus accumbens, cerebral white matter, caudate, ventral diencephalon, corpus callosum, and cerebral cortex (all $q\mathrm{BH} \leq 0.031$). The strongest correlation was observed in cerebral white matter ($\beta = -0.015$ rad per 10 years; $q\mathrm{BH} < 0.001$). $\varphi$ also decreased with age in subcortical gray matter ($\beta = -0.015$ rad per 10 years; $q\mathrm{BH} = 0.001$) and the whole brain ($\beta = -0.012$ rad per 10 years; $q\mathrm{BH} < 0.001$).

For volume, significant negative correlations between age and $V_{T1w,norm}$ were observed in the thalamus ($\beta = -0.033$ percentage points per 10 years; $q\mathrm{BH} < 0.001$), caudate ($\beta = -0.023$ percentage points per 10 years; $q\mathrm{BH} = 0.012$), and cerebral cortex ($\beta = -0.846$ percentage points per 10 years; $q\mathrm{BH} < 0.001$). Significant negative age-$V_{T1w,norm}$ correlations were also observed in the composite regions, namely subcortical gray matter ($\beta = -0.087$ percentage points per 10 years; $q\mathrm{BH} < 0.001$) and the whole brain ($\beta = -0.975$ percentage points per 10 years; $q\mathrm{BH} < 0.001$).

$d_{\mathrm{CSF},norm}$ were negatively correlated with age in 9 of the 14 individual brain regions: the pallidum, putamen, thalamus, nucleus accumbens, cerebral white matter, cerebellar cortex, caudate, hippocampus, and cerebral cortex (all $q\mathrm{BH} \leq 0.035$ ). Significant negative correlations were also observed in both composite regions: subcortical gray matter ($q\mathrm{BH} < 0.001$) and the whole brain ($q\mathrm{BH} = 0.005$).

No significant associations with age were observed for either ADC or ihMTR. Additional magnetization transfer measures including ihMTRinv, MTRs, MTRsinv, and MTRd are provided in Supplementary Table S1.

## 3.5 Interregional Biophysical Covariance

Sex-adjusted interregional correlation matrices and the corresponding hierarchical clustering results for all five imaging parameters (SWS, $\varphi$, ADC, ihMTR, $V_{T1w,norm}$) are presented in Figure 5. $d_{\mathrm{CSF},norm}$ was excluded from this analysis because it was derived from the T1w segmentation and was positively correlated with $V_{T1w,norm}$ in 11 of the 14 individual regions ($r = 0.406$ - $0.833$; all $q\text{BH} \leq 0.041$) and both composite regions ($r = 0.804$ – $0.847$; all $q\text{BH} < 0.001$). The stability of the parameter-specific clustering solutions, assessed using 1000 bootstrap resampling, is summarized in Supplementary Table ST2. Averaged across the five imaging parameters, ROI assignment recurrence was high (73.0 ± 5.2%), indicating good reproducibility of individual ROI assignments. In contrast, the median fixed-k ARI was relatively low (0.346 ± 0.082), suggesting limited reproducibility of the overall clustering configurations across bootstrap samples. This discrepancy may be attributable, at least in part, to the relatively small sample size and imbalanced cluster sizes. To account for potential instability in the global clustering structure, averaged co-association matrices were generated across 1,000 bootstrap resamples, as described in the Methods. Co-association matrices were constructed using either all five imaging parameters or only the three structural imaging parameters (ADC, ihMTR, and $V_{T1w,norm}$), excluding the two MRE biomechanical parameters (SWS and $\varphi$) (Figure 6, left and middle panels, respectively). In the resulting co-association matrices, ROI pairs with values exceeding 0.7 in both the 5-parameter and 3-parameter analyses were highlighted and considered to exhibit highly consistent co-clustering, reflecting coordinated interregional variations across imaging parameters. This empirical threshold was chosen to identify robustly associated ROI pairs, taking into consideration the variability in the global clustering structure. Comparison of the two matrices revealed three ROI pairs with co-association values exceeding an empirical threshold of 0.7: hippocampus-amygdala, putamen-pallidum, and cerebellar cortex-cerebellar white matter. In both the 5-parameter and 3-parameter analyses, the cerebellar cortex-cerebellar white matter pair exhibited the strongest association among the three region pairs (5-parameter: 0.89; 3-parameter: 0.90), followed by the hippocampus-amygdala pair (5-parameter: 0.80; 3-parameter: 0.86) and the putamen-pallidum pair (5-parameter: 0.71; 3-parameter: 0.76). Comparing association strengths between the two analyses revealed that the putamen-pallidum (–0.05) and hippocampus-amygdala (–0.06) pairs exhibited reduced associations when MRE-derived parameters were incorporated, whereas the association between the cerebellar cortex and cerebellar white matter remained practically unchanged.

# 4 Discussion

In this study, we established an in vivo mechano-structural volumetric mapping framework of the human brain by integrating high-resolution multifrequency 3D MRE, brain volume, water diffusivity, myelin-associated macromolecular structures, and biomechanical properties. Notably, we developed a whole-brain MRE acquisition with 1-mm isotropic resolution on a 3T clinical scanner, achieving a spatial resolution that, to our knowledge, has not previously been demonstrated in a clinical setting. Owing to the extensive brain coverage and high anatomical detail, we characterized the brain mechano-structural properties across 14 regions in healthy volunteers and investigated the biophysical covariance under the influence of physiological factors such as sex and age.

Comparison of brain tissue volumes delineated by T1-weighted MRI and MRE revealed that stiffness-based tissue delineation is affected by the tissue-CSF interface, where turbulent surface waves in the fluid induce particle motion that extends into the adjacent tissue, resulting in a mixture of solid- and fluid-like responses (Lilaj et al., 2021). This effect leads to a systematic underestimation of brain volume in MRE compared with T1w. The degree of MRE-based volume underestimation was directly correlated with proximity to CSF, with greater discrepancies observed in regions closer to CSF. Therefore, among the examined brain regions, the putamen and pallidum were the only structures showing comparable volumes between T1w- and stiffness-based delineation.

Despite the relatively narrow age range spanning young adulthood to late middle age in our cohort, $d_{\text{CSF}}$ exhibited the greatest age sensitivity, showing significant negative age associations in 9 of the 14 subregions, followed by MRE-derived viscosity, with significant associations in 8 of the 14 subregions. The negative association between $d_{\mathrm{CSF}}$ and age is likely related to age-associated brain atrophy (Scahill et al., 2003). Interestingly, regional brain volume was less sensitive to age, suggesting that local tissue-CSF spatial relationships may capture age-associated structural alterations not readily reflected by conventional volumetric measurements. This may reflect the sensitivity of distance-based metrics to subtle, spatially heterogeneous changes in tissue geometry and spatial distributions associated with age (Sele et al., 2020). Such heterogeneity is consistent with previous reports of distinct age-related volumetric and microstructural changes across hippocampal subfields (Wolf et al., 2015) and alterations in ventral-dorsal microstructural gradients within the putamen (Drori et al., 2022). Thus, $d_{\mathrm{CSF}}$ may provide complementary information to regional volumetry for characterizing age-associated brain remodeling. At the global level, both whole-brain stiffness and viscosity exhibited negative associations with age in our cohort, consistent with previous reports (Arani et al., 2015; Claros-Olivares et al., 2025; Herthum et al., 2022; Sack et al., 2011, 2009; Schattenfroh et al., 2026). However, in the present study, significant age-related associations in viscosity were observed across a greater number of subregions than those in stiffness. Given that viscosity may be more sensitive to cellular and axonal organization, network complexity, and fluid-solid interactions (Guo et al., 2012; Johnson et al., 2013), these findings suggest that viscosity may capture age-related changes in brain microstructural architecture and tissue heterogeneity more comprehensively than stiffness. This hypothesis, however, warrants further investigation in larger cohorts spanning a broader age range.

The cluster analysis and subsequent assessment of co-association matrices across biophysical properties identified three region pairs exhibiting pronounced structural and biomechanical coordination in our cohort. First, the cerebellar cortex and white matter exhibited pronounced coordination, significantly exceeding that observed between their cerebral counterparts (co-association 0.89 vs. 0.69). This finding may indicate stronger tissue-level coupling between cerebellar cortical and white-matter compartments in anatomical organization and developmental coordination. The cerebellar cortex is closely integrated with its underlying, highly organized branching white-matter architecture (Standring and Gray, 2009), potentially promoting coordinated variations in tissue microstructure and biomechanical properties. In contrast, cerebral white matter comprises heterogeneous association, commissural, and projection fiber systems, each with distinct anatomical connections and maturation trajectories (Catani and Thiebautdeschotten, 2008; Lebel et al., 2012), potentially resulting in less synchronized variations with the cerebral cortex. Second, the pronounced coordination between the hippocampus and amygdala may partly reflect their anatomical interconnections, including pathways involving the ventral hippocampus and basolateral amygdala complex. As both structures contribute to memory and emotional processing (Richardson et al., 2004), their functional interactions may also contribute to the coordinated variations in tissue microstructure and biomechanical properties. Third, the putamen and pallidum pair within the basal ganglia also exhibited pronounced covariance. This finding may reflect their close anatomical connectivity and shared circuit organization. In particular, the putamen provides major inhibitory projections to both the external and internal segments of the globus pallidus, potentially contributing to coordinated tissue organization and biomechanical properties (Lévesque and Parent, 2005; Kita et al., 2006). Their functional integration within basal ganglia circuits may further support coordinated variations in regional microstructure.

Furthermore, comparison of regional coordination with and without incorporating biomechanical properties revealed reduced coordination for two of the three aforementioned region pairs: the hippocampus-amygdala and putamen-pallidum pairs. This suggests that incorporating biomechanical characteristics may reveal additional differences in the degree of interregional coordination, indicating that structural and biomechanical properties capture complementary aspects of tissue organization. Interestingly, repeating the clustering and association analyses using regional correlations without adjusting for sex yielded the same highly coordinated regional pairs (Supplemental Figure SF1). This consistency suggests that sex was not a major determinant of the observed coordination patterns in our cohort, whereas age-related variability may have played a more prominent role.

Although encouraging, several limitations of this study should be acknowledged. First, the relatively narrow age range of our cohort did not encompass the periods of brain maturation or aging. Therefore, the observed structural and biomechanical coordination across brain regions should be interpreted within the context of age-associated maintenance and remodeling. Second, the cross-sectional design allowed us to characterize age-related associations but could not directly capture the exact longitudinal trajectories of brain remodeling. Third, the relatively small sample size may have affected the performance of the clustering analysis. To mitigate this limitation, we implemented a bootstrap-based strategy and applied stringent cutoff thresholds for co-association to enhance the robustness and reproducibility of the identified clusters.

In conclusion, we developed a 3D MRE sequence providing 1-mm isotropic resolution with whole-brain coverage. By integrating this approach into complementary MRI techniques at matching spatial resolution and coverage, we established a framework for comprehensive in vivo mechano-structural mapping of the human brain. The resulting multimodal datasets enabled clustering analysis to identify regional pairs exhibiting coordinated biophysical characteristics. These pairs showed notable anatomical proximity and known functional interconnections, suggesting that regional coordination patterns may partly reflect the underlying anatomical and functional organization. These observations provide a reference for further investigations into how brain pathology may affect the coordination of regional structural and biomechanical properties. Longitudinal studies and larger cohorts will be necessary for validating the observed spatial mechano-structural profiles and establishing their potential relevance to disease-related brain remodeling detected by MRI.

## Acknowledgment

Funded by the Deutsche Forschungsgemeinschaft (DFG, German Research Foundation) – grant numbers 460333672 CRC1540 EBM, RTG2260 BIOQIC, CRC1340 Matrix-in-vision, FOR5628, 540759292 Sa901/33-1 M5,Heisenberg Grant GU 1726/5-1-Nr: 504873209

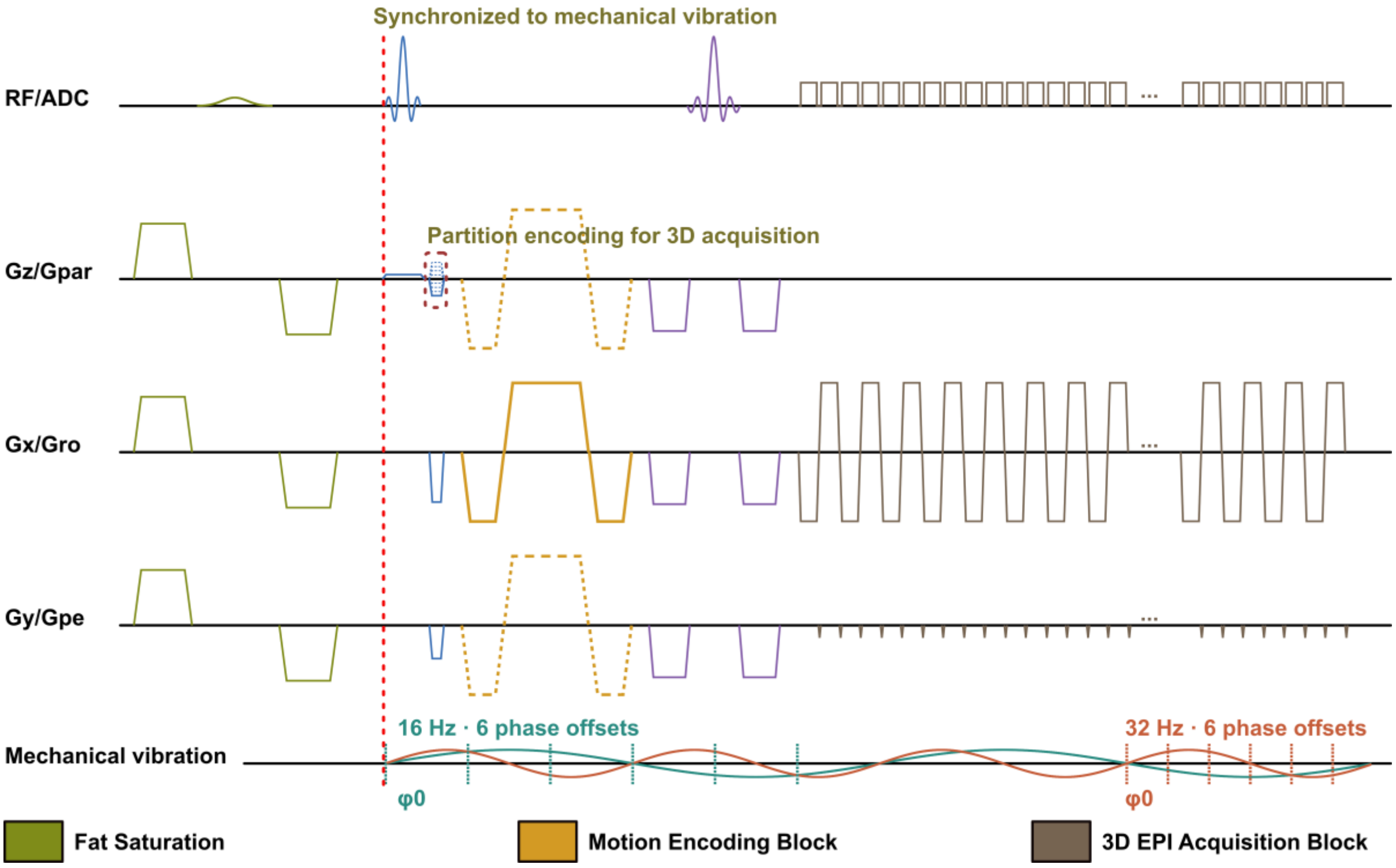

**Figure 1. Schematic of the 3D spin-echo EPI-based MRE sequence.** Fat saturation is followed by slab-selective excitation, partition encoding, motion encoding, refocusing, and a stack of EPI acquisitions. The partition-encoding gradient is varied between repetitions, with one kz plane acquired per excitation. RF excitation is synchronized with continuous mechanical vibration at 16 and 32 Hz. At each vibration frequency, first-order moment-nulling motion-encoding gradients (MEGs) are applied successively along three orthogonal directions. Six evenly distributed phase offsets are acquired for each direction, resulting in a 3 MEG directions × 6 phase offsets encoding scheme at each frequency to resolve the displacement field.

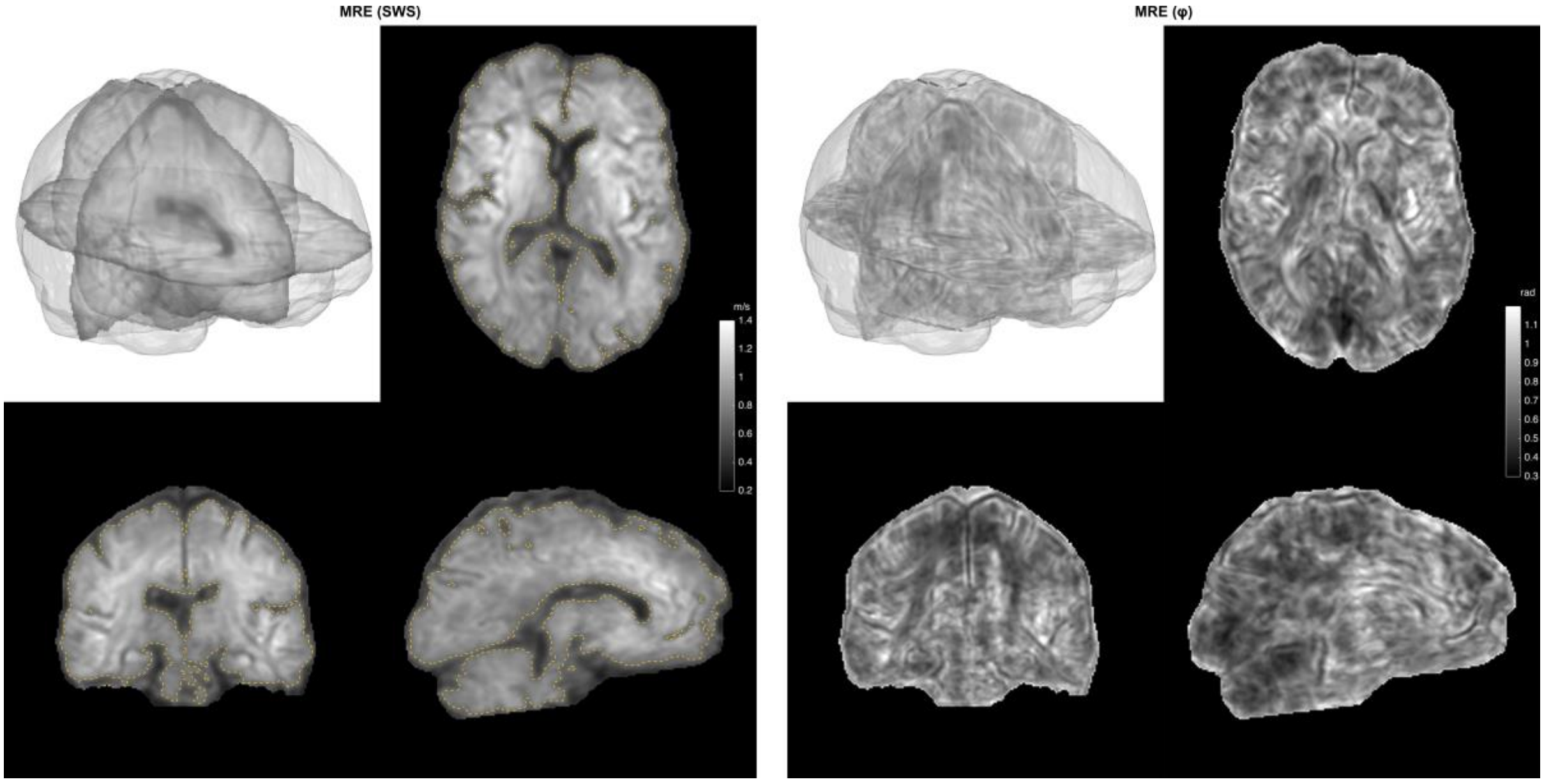

**Figure 2. SWS and $\varphi$ maps obtained from 3D MRE in a healthy 24-year-old male volunteer, displayed in axial (Ax), coronal (Cor), and sagittal (Sag) views, as well as in a combined 3D representation.** Yellow contours overlaid on the SWS maps delineate the MRE analysis volume defined by an SWS threshold.

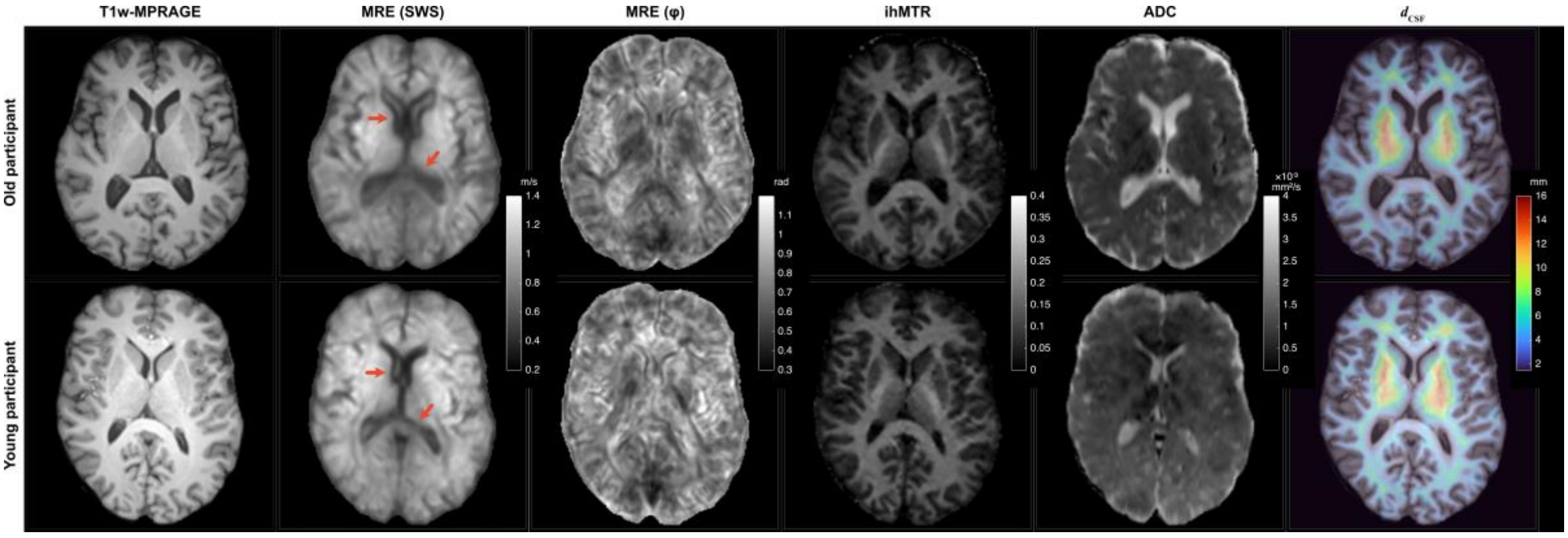

**Figure 3. Representative axial multimodal parameter maps of two healthy participants.** Maps from an old participant (61 years, female; top row) and a young participant (24 years, male; bottom row) are shown in their respective native anatomical space. From left to right: T1-weighted MPRAGE image, MRE-derived shear wave speed (SWS, m/s) map, MRE-derived loss angle ($\varphi$, rad) map, map of inhomogeneous magnetization transfer ratio (ihMTR), apparent diffusion coefficient (ADC, $\times 10^{-3}$ $mm^2/s$) map, and distance-to-CSF ($d_{\text{CSF}}$) map. Red arrows highlight ventricular regions where the apparent low-SWS areas extend beyond the ventricular boundaries visible on the corresponding T1-weighted images, indicating apparent ventricular enlargement that may reflect tissue–fluid interface effects in MRE.

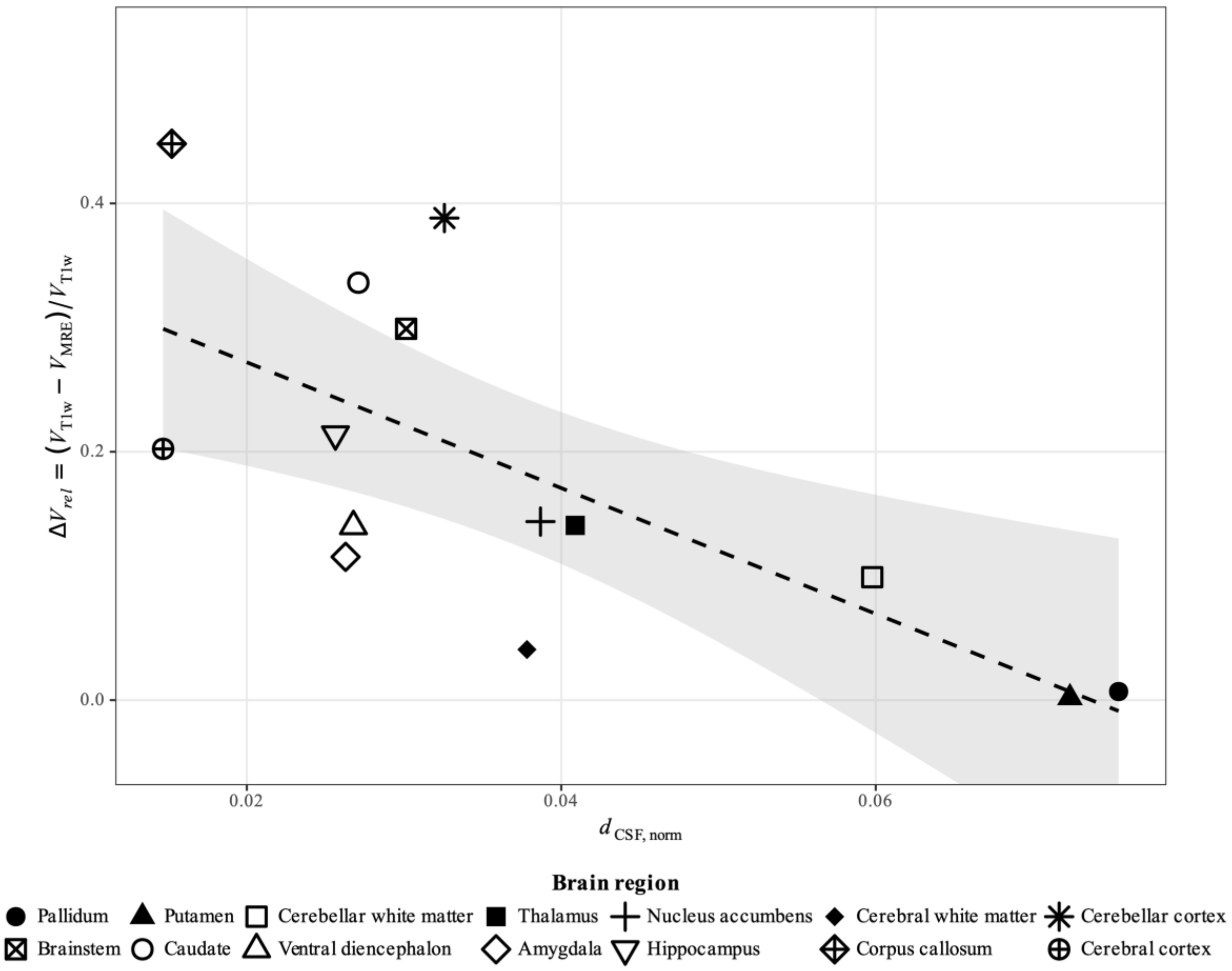

**Figure 4. Correlation between distance to CSF ($d_{\text{CSF}}$) and the difference in regional volume estimates ($\Delta V_{rel}$) derived from T1-weighted imaging and stiffness-based MRE across 14 brain regions.** The symbols represent the group mean. Normalized distance to cerebrospinal fluid (CSF) $d_{\text{CSF,norm}}$, was calculated as $d_{\text{CSF}}/\text{eTIV}^{1/3}$. The relative volume difference $\Delta V_{rel}$, was calculated as $(V_{T1w} - V_{MRE})/V_{T1w}$. The negative correlation between $d_{\text{CSF,norm}}$, and the relative volume difference $\Delta V_{rel}$ indicates that CSF proximity negatively affects stiffness-based volume estimates. Regions farther away from CSF (pallidum, putamen) exhibit volumes comparable to those delineated by T1-weighted MRI, whereas regions closer to CSF show smaller stiffness-based volumes, likely due to fluid-interface effects. The dashed line represents the ordinary least-squares fit, while the gray band indicates the pointwise 95% confidence interval.

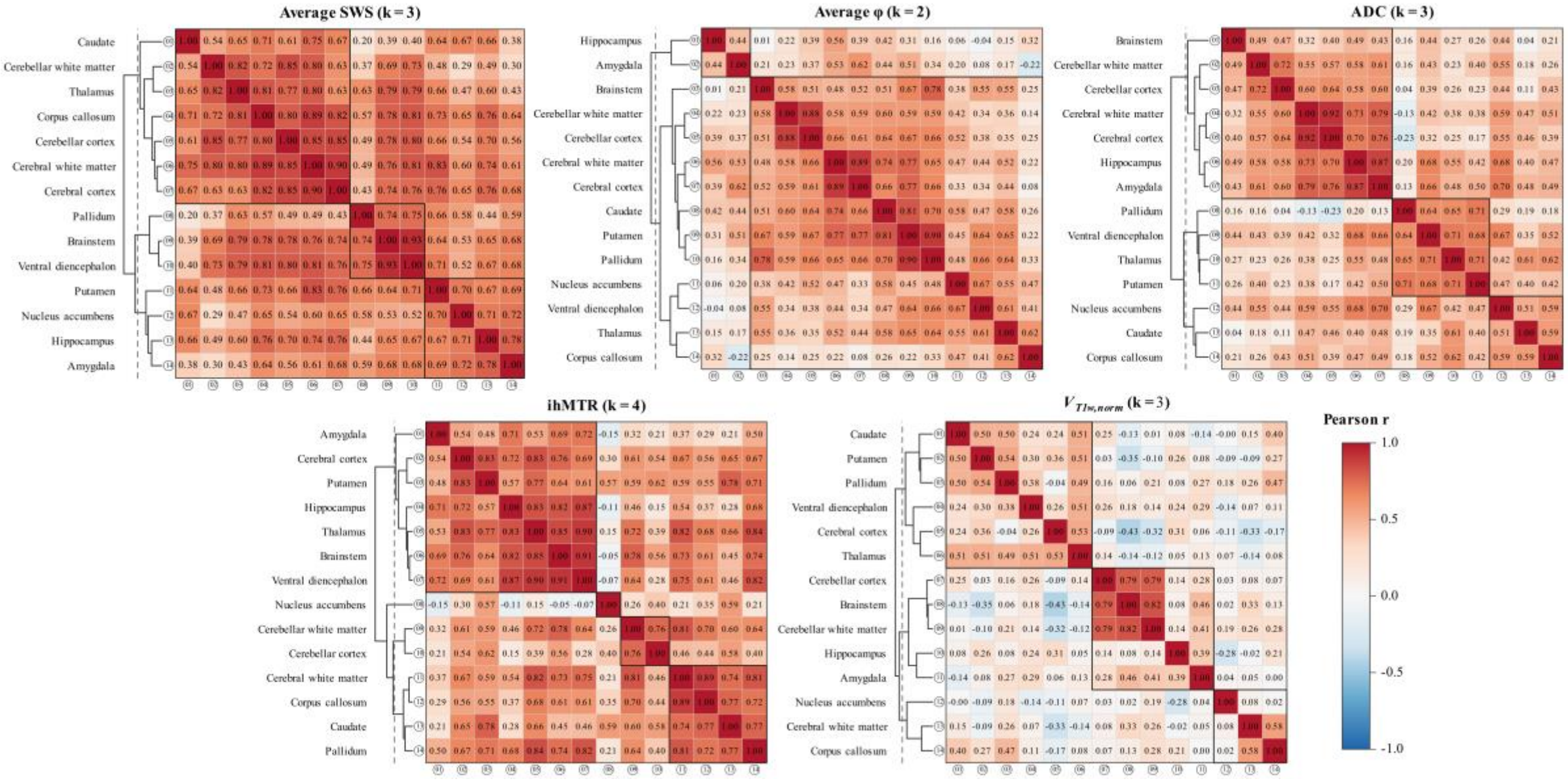

**Figure 5. Interregional correlation matrices across 14 brain regions for all five biophysical imaging parameters and the corresponding hierarchical clustering analysis.** Heatmaps show sex-adjusted Pearson correlation coefficients between all pairs of brain regions across participants for magnetic resonance elastography (MRE)-derived shear wave speed (SWS), loss angle ($\varphi$), apparent diffusion coefficient (ADC), inhomogeneous magnetization transfer ratio (ihMTR), and normalized T1w volumes ($V_{T1w,norm}$). The corresponding dendrograms illustrate the hierarchical relationships among brain regions identified by clustering analysis. *k* represents the number of clusters with the highest silhouette score. Dashed vertical lines indicate the dendrogram cut levels, and block outlines delineate the resulting clusters.

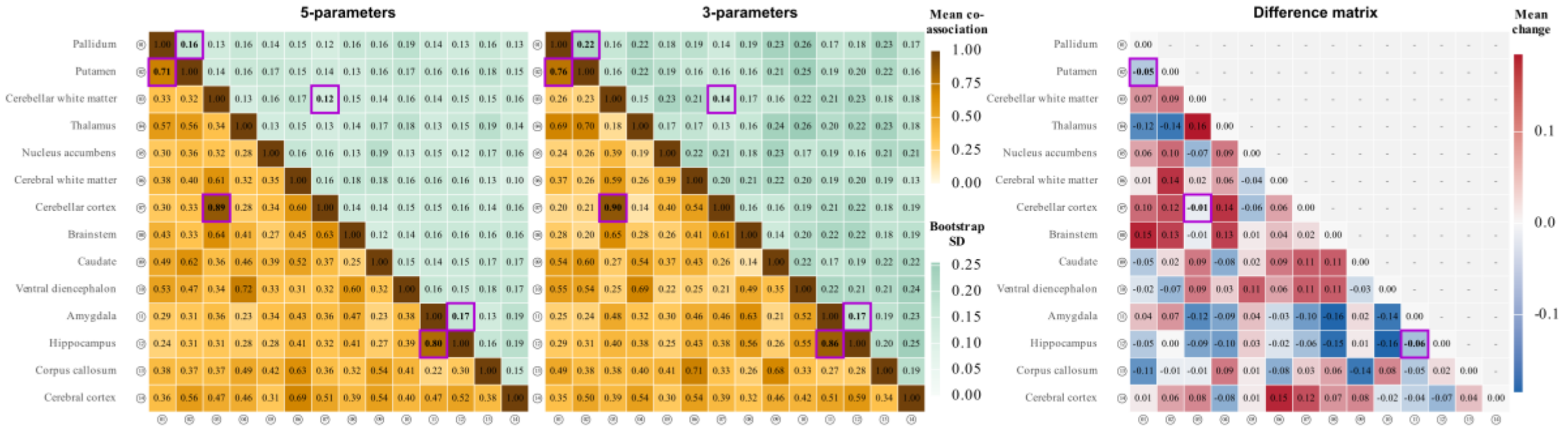

**Figure 6. Co-association matrices derived from all five biophysical imaging parameters and from the three structural imaging parameters (excluding the two MRE-derived parameters), together with the difference between the two matrices.** Clustering was based on sex-adjusted interregional correlations. The lower triangles of the two co-association matrices show the mean co-association values across bootstrap resamples, whereas the upper triangles show the corresponding standard deviations. The difference matrix was calculated by subtracting the 3-parameter matrix from the 5-parameter matrix. Region pairs with mean co-association values $\geq 0.70$ in both matrices, indicating strong mechano-structural coordination, are highlighted with purple outlines.

**Table 1.** Sex-adjusted correlations between imaging parameters and age across brain regions.

| **Brain region** | **SWS (m/s)** | | **φ (rad)** | | **ihMTR** | | **ADC ($\times 10^{-3}$ $mm^2/s$)** | | $V_{T1w,norm}$ | | $d_{\mathrm{CSF},norm}$ | |
| --- | --- | --- | --- | --- | --- | --- | --- | --- | --- | --- | --- | --- |
| | **β per 10 years (95% CI)** | $q\mathrm{BH}$ | **β per 10 years (95% CI)** | $q\mathrm{BH}$ | **β per 10 years (95% CI)** | $q\mathrm{BH}$ | **β per 10 years (95% CI)** | $q\mathrm{BH}$ | **β per 10 years (95% CI)** | $q\mathrm{BH}$ | **β per 10 years (95% CI)** | $q\mathrm{BH}$ |
| Pallidum | -0.002 (-0.020, 0.016) | 0.832 | -0.017 (-0.033, -0.000) | 0.068 | -0.003 (-0.006, -0.000) | 0.459 | 0.003 (-0.067, 0.073) | 0.995 | -0.003 (-0.008, 0.002) | 0.435) | -0.002 (-0.003, -0.001) | **<0.001** |
| Putamen | -0.017 (-0.032, -0.003) | 0.062 | -0.017 (-0.029, -0.005) | **0.021** | -0.001 (-0.003, 0.002) | 0.667 | -0.029 (-0.075, 0.016) | 0.913 | -0.019 (-0.034, -0.004) | 0.060 | -0.002 (-0.002, -0.001) | **<0.001** |
| Cerebellar white matter | -0.005 (-0.015, 0.006) | 0.584 | -0.007 (-0.015, 0.002) | 0.123 | -0.003 (-0.007, 0.001) | 0.459 | -0.031 (-0.067, 0.006) | 0.913 | 0.036 (-0.032, 0.104) | 0.435 | -0.001 (-0.002, 0.001) | 0.488 |
| Thalamus | -0.005 (-0.020, 0.010) | 0.700 | -0.020 (-0.032, -0.008) | **0.013** | -0.001 (-0.004, 0.002) | 0.667 | 0.014 (-0.034, 0.063) | 0.995 | -0.033 (-0.047, -0.019) | **<0.001** | -0.001 (-0.001, -0.000) | **0.002** |
| Nucleus accumbens | -0.018 (-0.036, 0.000) | 0.119 | -0.017 (-0.031, -0.003) | **0.031** | -0.003 (-0.007, 0.002) | 0.459 | -0.042 (-0.106, 0.021) | 0.913 | 0.001 (-0.001, 0.003) | 0.638 | -0.002 (-0.002, -0.001) | **<0.001** |
| Cerebral white matter | -0.010 (-0.019, -0.000) | 0.119 | -0.015 (-0.021, -0.009) | **<0.001** | -0.002 (-0.005, 0.000) | 0.459 | -0.010 (-0.045, 0.024) | 0.995 | -0.089 (-0.500, 0.323) | 0.712 | -0.001 (-0.001, -0.001) | **<0.001** |
| Cerebellar cortex | -0.011 (-0.019, -0.002) | 0.062 | -0.009 (-0.017, -0.000) | 0.068 | -0.003 (-0.007, 0.002) | 0.496 | 0.000 (-0.038, 0.039) | 0.995 | -0.008 (-0.274, 0.258) | 0.952 | -0.001 (-0.001, -0.000) | **0.035** |
| Brainstem | -0.003 (-0.016, 0.011) | 0.755 | -0.008 (-0.016, 0.000) | 0.073 | -0.002 (-0.007, 0.003) | 0.599 | -0.005 (-0.058, 0.049) | 0.995 | 0.025 (-0.011, 0.062) | 0.375 | 0.000 (-0.000, 0.001) | 0.394 |
| Caudate | -0.026 (-0.047, -0.005) | 0.062 | -0.017 (-0.031, -0.003) | **0.031** | -0.002 (-0.004, 0.001) | 0.459 | 0.028 (-0.033, 0.090) | 0.995 | -0.023 (-0.037, -0.009) | **0.012** | -0.001 (-0.002, -0.001) | **0.002** |
| Ventral diencephalon | -0.004 (-0.017, 0.009) | 0.703 | -0.010 (-0.019, -0.002) | **0.031** | -0.001 (-0.006, 0.003) | 0.667 | -0.003 (-0.049, 0.044) | 0.995 | -0.006 (-0.012, -0.001) | 0.070 | -0.000 (-0.000, 0.000) | 0.119 |
| Amygdala | -0.003 (-0.014, 0.009) | 0.711 | -0.005 (-0.014, 0.005) | 0.312 | 0.002 (-0.002, 0.006) | 0.599 | -0.015 (-0.060, 0.029) | 0.995 | 0.002 (-0.003, 0.006) | 0.578 | 0.000 (-0.000, 0.001) | 0.231 |
| Hippocampus | -0.010 (-0.021, 0.001) | 0.162 | -0.008 (-0.019, 0.002) | 0.126 | -0.000 (-0.004, 0.003) | 0.910 | -0.007 (-0.050, 0.036) | 0.995 | -0.006 (-0.017, 0.006) | 0.435 | -0.001 (-0.001, -0.000) | **<0.001** |
| Corpus callosum | -0.011 (-0.029, 0.006) | 0.332 | -0.022 (-0.040, -0.005) | **0.031** | -0.002 (-0.006, 0.001) | 0.459 | -0.008 (-0.053, 0.037) | 0.995 | -0.006 (-0.016, 0.005) | 0.435 | -0.000 (-0.001, 0.000) | 0.191 |
| Cerebral cortex | -0.015 (-0.026, -0.004) | 0.062 | -0.009 (-0.014, -0.003) | **0.016** | -0.000 (-0.002, 0.002) | 0.872 | 0.006 (-0.034, 0.045) | 0.995 | -0.846 (-1.178, -0.515) | **<0.001** | -0.000 (-0.001, -0.000) | **<0.001** |
| Subcortical gray matter | -0.012 (-0.025, -0.000) | **0.046** | -0.015 (-0.023, -0.007) | **0.001** | -0.001 (-0.004, 0.002) | 0.486 | -0.001 (-0.041, 0.039) | 0.969 | -0.087 (-0.128, -0.046) | **<0.001** | -0.001 (-0.001, -0.001) | **<0.001** |
| Whole brain | -0.011 (-0.021, -0.001) | **0.046** | -0.012 (-0.018, -0.007) | **<0.001** | -0.001 (-0.004, 0.001) | 0.486 | -0.004 (-0.038, 0.030) | 0.969 | -0.975 (-1.487, -0.463) | **<0.001** | -0.001 (-0.001, -0.000) | **0.005** |

Values are unstandardized coefficients for age (β), expressed per 10-year increase, with 95% confidence intervals. Bold indicates $q\mathrm{BH} < 0.05$. SWS, shear wave speed; φ, loss angle (rad); ihMTR, inhomogeneous magnetization transfer ratio; ADC, apparent diffusion coefficient; $V_{T1w,norm}$ normalized T1w volumes; $d_{\mathrm{CSF,norm}}$ normalized distance to CSF.

**Table 2. Group mean ± SD and range of each imaging parameter across all brain regions.**

| Brain region | SWS (m/s) | | $\varphi$ (rad) | | ihMTR | | ADC ($\times 10^{-3}$ $mm^2/s$) | | $V_{T1w,norm}$ | | $d_{\text{CSF,norm}}$ | |
|---|---|---|---|---|---|---|---|---|---|---|---|---|
| | **Mean ± SD** | **Min–Max** | **Mean ± SD** | **Min–Max** | **Mean ± SD** | **Min–Max** | **Mean ± SD** | **Min–Max** | **Mean ± SD** | **Min–Max** | **Mean ± SD** | **Min–Max** |
| Pallidum | 0.992 ± 0.059 | 0.826–1.084 | 0.793 ± 0.057 | 0.711–0.937 | 0.123 ± 0.011 | 0.090–0.140 | 0.682 ± 0.220 | 0.182–1.179 | 0.218 ± 0.016 | 0.172–0.252 | 0.075 ± 0.004 | 0.067–0.082 |
| Putamen | 1.124 ± 0.051 | 1.034–1.212 | 0.749 ± 0.043 | 0.667–0.861 | 0.091 ± 0.007 | 0.068–0.103 | 0.837 ± 0.153 | 0.571–1.295 | 0.699 ± 0.053 | 0.617–0.830 | 0.072 ± 0.003 | 0.068–0.077 |
| Cerebellar white matter | 0.874 ± 0.035 | 0.812–0.928 | 0.650 ± 0.030 | 0.608–0.721 | 0.131 ± 0.014 | 0.089–0.164 | 0.884 ± 0.123 | 0.680–1.093 | 1.938 ± 0.222 | 1.312–2.257 | 0.060 ± 0.005 | 0.048–0.068 |
| Thalamus | 0.899 ± 0.047 | 0.820–0.992 | 0.779 ± 0.045 | 0.678–0.844 | 0.120 ± 0.010 | 0.077–0.130 | 0.974 ± 0.155 | 0.659–1.411 | 0.928 ± 0.062 | 0.797–1.030 | 0.041 ± 0.002 | 0.037–0.045 |
| Nucleus accumbens | 0.900 ± 0.062 | 0.789–1.025 | 0.765 ± 0.048 | 0.656–0.832 | 0.079 ± 0.014 | 0.046–0.104 | 0.986 ± 0.207 | 0.584–1.401 | 0.084 ± 0.006 | 0.071–0.096 | 0.039 ± 0.003 | 0.033–0.044 |
| Cerebral white matter | 0.952 ± 0.034 | 0.893–1.007 | 0.726 ± 0.029 | 0.678–0.798 | 0.134 ± 0.010 | 0.104–0.149 | 0.973 ± 0.114 | 0.812–1.328 | 29.917 ± 1.300 | 27.264–32.318 | 0.038 ± 0.002 | 0.034–0.041 |
| Cerebellar cortex | 0.813 ± 0.029 | 0.763–0.863 | 0.651 ± 0.031 | 0.607–0.718 | 0.063 ± 0.017 | 0.037–0.119 | 0.976 ± 0.121 | 0.802–1.253 | 6.634 ± 0.835 | 4.563–8.234 | 0.033 ± 0.002 | 0.026–0.037 |
| Brainstem | 0.787 ± 0.042 | 0.682–0.852 | 0.796 ± 0.029 | 0.727–0.847 | 0.159 ± 0.017 | 0.092–0.183 | 0.941 ± 0.178 | 0.520–1.275 | 1.236 ± 0.119 | 0.883–1.423 | 0.030 ± 0.001 | 0.027–0.032 |
| Caudate | 0.919 ± 0.074 | 0.814–1.068 | 0.809 ± 0.050 | 0.695–0.911 | 0.078 ± 0.008 | 0.062–0.089 | 1.101 ± 0.197 | 0.761–1.543 | 0.538 ± 0.053 | 0.438–0.660 | 0.027 ± 0.003 | 0.023–0.032 |
| Ventral diencephalon | 0.835 ± 0.042 | 0.723–0.914 | 0.788 ± 0.031 | 0.706–0.849 | 0.143 ± 0.014 | 0.085–0.159 | 0.938 ± 0.149 | 0.659–1.188 | 0.542 ± 0.020 | 0.496–0.581 | 0.027 ± 0.001 | 0.024–0.028 |
| Amygdala | 0.911 ± 0.038 | 0.843–0.976 | 0.739 ± 0.030 | 0.692–0.813 | 0.085 ± 0.012 | 0.053–0.109 | 1.031 ± 0.140 | 0.794–1.364 | 0.229 ± 0.015 | 0.199–0.264 | 0.026 ± 0.001 | 0.023–0.029 |
| Hippocampus | 0.834 ± 0.038 | 0.758–0.903 | 0.774 ± 0.035 | 0.708–0.847 | 0.089 ± 0.012 | 0.040–0.101 | 1.068 ± 0.136 | 0.790–1.407 | 0.563 ± 0.037 | 0.496–0.661 | 0.026 ± 0.001 | 0.022–0.028 |
| Corpus callosum | 0.784 ± 0.057 | 0.675–0.928 | 0.867 ± 0.062 | 0.717–0.966 | 0.146 ± 0.011 | 0.119–0.164 | 1.122 ± 0.144 | 0.822–1.473 | 0.257 ± 0.036 | 0.200–0.334 | 0.015 ± 0.002 | 0.012–0.018 |
| Cerebral cortex | 0.862 ± 0.040 | 0.801–0.924 | 0.757 ± 0.026 | 0.714–0.823 | 0.071 ± 0.006 | 0.049–0.081 | 1.129 ± 0.127 | 0.963–1.489 | 27.144 ± 1.511 | 24.097–30.142 | 0.015 ± 0.001 | 0.013–0.016 |
| Subcortical gray matter | 0.942 ± 0.041 | 0.855–1.020 | 0.774 ± 0.032 | 0.712–0.841 | 0.105 ± 0.009 | 0.069–0.114 | 0.962 ± 0.126 | 0.704–1.288 | 3.801 ± 0.172 | 3.396–4.161 | 0.042 ± 0.002 | 0.038–0.045 |
| Whole brain | 0.905 ± 0.036 | 0.852–0.963 | 0.733 ± 0.026 | 0.696–0.801 | 0.102 ± 0.008 | 0.074–0.118 | 1.030 ± 0.109 | 0.866–1.358 | 70.927 ± 2.060 | 64.886–74.798 | 0.029 ± 0.001 | 0.026–0.032 |

# Supplementary Material

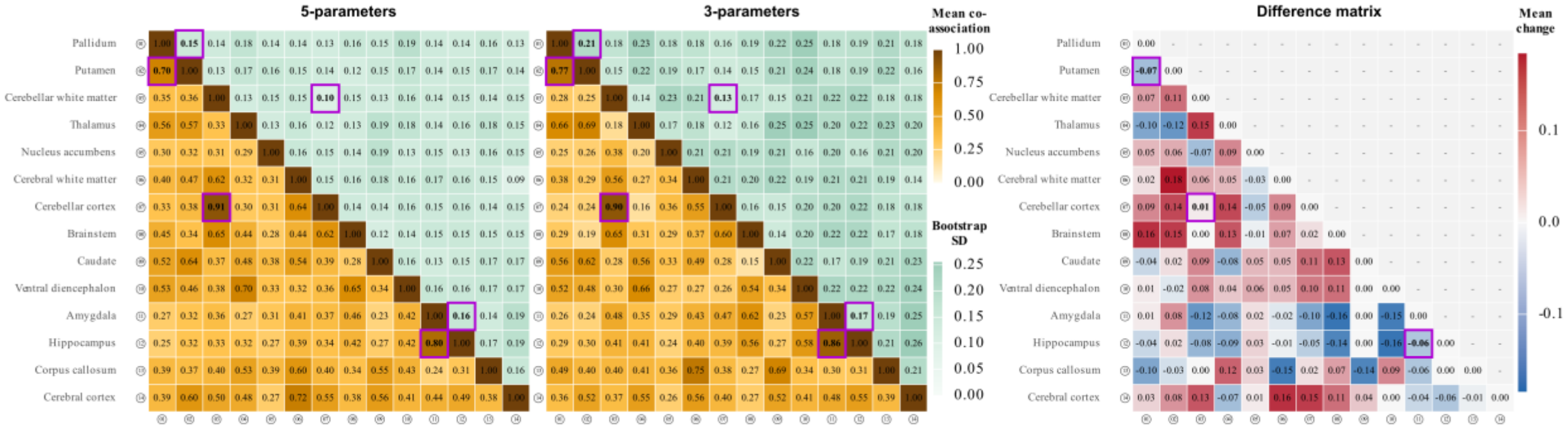

**Supplemental Figure 1. Co-association matrices derived from all five biophysical imaging parameters and from the three structural imaging parameters (excluding the two MRE-derived parameters), together with the difference between the two matrices.** Clustering was based on without sex-adjusted interregional correlations. The lower triangles of the two co-association matrices show the mean co-association values across bootstrap resamples, whereas the upper triangles show the corresponding standard deviations. The difference matrix was calculated by subtracting the 3-parameter matrix from the 5-parameter matrix. Region pairs with mean co-association values $\geq 0.70$ in both matrices, indicating strong mechano-structural coordination, are highlighted with purple outlines.

**Supplemental Table ST1:** Group descriptive statistics and age dependency of 0ther magnetization transfer measures.

| Brain region | ihMTRinv | | MTRs | | MTRsinv | | MTRd | |
|---|---|---|---|---|---|---|---|---|
| | **Mean ± SD<br>Min–Max** | **β (95% CI)<br>*q*BH** | **Mean ± SD<br>Min–Max** | **β (95% CI)<br>*q*BH** | **Mean ± SD<br>Min–Max** | **β (95% CI)<br>*q*BH** | **Mean ± SD<br>Min–Max** | **β (95% CI)<br>*q*BH** |
| Pallidum | 0.204 ± 0.020<br>0.148–0.234 | -0.006 (-0.011, 0.000)<br>0.557 | 0.188 ± 0.006<br>0.175–0.204 | 0.000 (-0.002, 0.002)<br>0.993 | 0.231 ± 0.009<br>0.213–0.257 | 0.000 (-0.003, 0.003)<br>0.970 | 0.249 ± 0.009<br>0.229–0.268 | -0.002 (-0.004, 0.001)<br>0.663 |
| Putamen | 0.144 ± 0.013<br>0.106–0.165 | -0.001 (-0.005, 0.003)<br>0.883 | 0.174 ± 0.005<br>0.165–0.192 | 0.000 (-0.001, 0.002)<br>0.926 | 0.212 ± 0.008<br>0.198–0.237 | 0.001 (-0.002, 0.003)<br>0.832 | 0.220 ± 0.008<br>0.207–0.239 | 0.000 (-0.002, 0.003)<br>0.932 |
| Cerebellar white matter | 0.225 ± 0.029<br>0.149–0.292 | -0.005 (-0.013, 0.004)<br>0.567 | 0.194 ± 0.010<br>0.174–0.212 | -0.001 (-0.004, 0.002)<br>0.926 | 0.241 ± 0.015<br>0.212–0.269 | -0.001 (-0.006, 0.003)<br>0.832 | 0.259 ± 0.015<br>0.232–0.294 | -0.002 (-0.007, 0.002)<br>0.663 |
| Thalamus | 0.200 ± 0.019<br>0.125–0.220 | -0.002 (-0.008, 0.005)<br>0.883 | 0.188 ± 0.006<br>0.175–0.203 | -0.001 (-0.002, 0.001)<br>0.926 | 0.232 ± 0.009<br>0.213–0.255 | -0.001 (-0.004, 0.002)<br>0.832 | 0.248 ± 0.009<br>0.223–0.264 | -0.001 (-0.004, 0.002)<br>0.663 |
| Nucleus accumbens | 0.120 ± 0.022<br>0.069–0.158 | -0.004 (-0.011, 0.002)<br>0.557 | 0.164 ± 0.009<br>0.145–0.192 | 0.000 (-0.003, 0.003)<br>0.993 | 0.197 ± 0.013<br>0.170–0.238 | 0.000 (-0.004, 0.004)<br>0.970 | 0.204 ± 0.010<br>0.186–0.226 | -0.001 (-0.004, 0.002)<br>0.663 |
| Cerebral white matter | 0.228 ± 0.019<br>0.176–0.259 | -0.005 (-0.011, 0.001)<br>0.557 | 0.191 ± 0.007<br>0.175–0.202 | -0.001 (-0.003, 0.001)<br>0.926 | 0.237 ± 0.010<br>0.213–0.254 | -0.001 (-0.004, 0.002)<br>0.832 | 0.258 ± 0.010<br>0.232–0.274 | -0.002 (-0.005, 0.001)<br>0.663 |
| Cerebellar cortex | 0.089 ± 0.016<br>0.059–0.141 | -0.001 (-0.005, 0.004)<br>0.910 | 0.154 ± 0.012<br>0.137–0.195 | 0.001 (-0.003, 0.005)<br>0.939 | 0.180 ± 0.012<br>0.161–0.208 | 0.001 (-0.003, 0.005)<br>0.832 | 0.184 ± 0.018<br>0.162–0.249 | -0.001 (-0.006, 0.005)<br>0.913 |
| Brainstem | 0.282 ± 0.031<br>0.162–0.324 | -0.002 (-0.012, 0.008)<br>0.883 | 0.203 ± 0.009<br>0.186–0.217 | -0.000 (-0.003, 0.003)<br>0.993 | 0.256 ± 0.013<br>0.233–0.275 | 0.000 (-0.004, 0.004)<br>0.970 | 0.282 ± 0.013<br>0.254–0.306 | -0.001 (-0.005, 0.003)<br>0.663 |
| Caudate | 0.119 ± 0.013<br>0.093–0.137 | -0.003 (-0.007, 0.001)<br>0.557 | 0.160 ± 0.008<br>0.132–0.179 | -0.002 (-0.004, 0.001)<br>0.926 | 0.192 ± 0.012<br>0.155–0.219 | -0.002 (-0.006, 0.002)<br>0.832 | 0.199 ± 0.011<br>0.165–0.220 | -0.003 (-0.006, 0.001)<br>0.663 |
| Ventral diencephalon | 0.243 ± 0.026<br>0.142–0.282 | -0.003 (-0.011, 0.005)<br>0.839 | 0.189 ± 0.006<br>0.178–0.200 | -0.001 (-0.003, 0.000)<br>0.926 | 0.234 ± 0.008<br>0.218–0.250 | -0.002 (-0.004, 0.001)<br>0.832 | 0.260 ± 0.009<br>0.236–0.279 | -0.002 (-0.005, 0.001)<br>0.663 |
| Amygdala | 0.131 ± 0.020<br>0.083–0.170 | 0.003 (-0.003, 0.009)<br>0.599 | 0.166 ± 0.008<br>0.155–0.184 | -0.000 (-0.002, 0.002)<br>0.993 | 0.200 ± 0.011<br>0.185–0.226 | -0.000 (-0.003, 0.003)<br>0.970 | 0.208 ± 0.009<br>0.190–0.224 | 0.001 (-0.002, 0.003)<br>0.663 |
| Hippocampus | 0.136 ± 0.019<br>0.060–0.156 | -0.000 (-0.006, 0.005)<br>0.910 | 0.164 ± 0.006<br>0.149–0.174 | -0.001 (-0.002, 0.001)<br>0.926 | 0.198 ± 0.008<br>0.175–0.211 | -0.001 (-0.003, 0.002)<br>0.832 | 0.209 ± 0.008<br>0.186–0.222 | -0.001 (-0.003, 0.002)<br>0.663 |
| Corpus callosum | 0.259 ± 0.025<br>0.205–0.302 | -0.005 (-0.012, 0.003)<br>0.557 | 0.199 ± 0.010<br>0.176–0.218 | -0.001 (-0.004, 0.002)<br>0.926 | 0.252 ± 0.015<br>0.218–0.281 | -0.002 (-0.007, 0.003)<br>0.832 | 0.272 ± 0.014<br>0.239–0.295 | -0.003 (-0.007, 0.002)<br>0.663 |
| Cerebral cortex | 0.107 ± 0.009<br>0.075–0.125 | -0.000 (-0.003, 0.003)<br>0.910 | 0.153 ± 0.005<br>0.140–0.163 | -0.001 (-0.002, 0.001)<br>0.926 | 0.182 ± 0.007<br>0.165–0.197 | -0.001 (-0.003, 0.001)<br>0.832 | 0.188 ± 0.006<br>0.173–0.202 | -0.001 (-0.003, 0.001)<br>0.663 |
| Subcortical gray matter | 0.169 ± 0.016<br>0.110–0.187 | -0.002 (-0.006, 0.003)<br>0.510 | 0.176 ± 0.005<br>0.164–0.190 | -0.001 (-0.002, 0.001)<br>0.692 | 0.215 ± 0.008<br>0.198–0.235 | -0.001 (-0.003, 0.002)<br>0.749 | 0.229 ± 0.008<br>0.212–0.243 | -0.001 (-0.003, 0.001)<br>0.470 |
| Whole brain | 0.166 ± 0.014<br>0.122–0.189 | -0.002 (-0.006, 0.003)<br>0.510 | 0.173 ± 0.006<br>0.157–0.183 | -0.000 (-0.002, 0.002)<br>0.692 | 0.210 ± 0.009<br>0.188–0.227 | -0.000 (-0.003, 0.002)<br>0.749 | 0.223 ± 0.009<br>0.201–0.237 | -0.001 (-0.004, 0.002)<br>0.470 |

Descriptive values are mean ± SD and observed range across all participants. Regression values are unstandardized coefficients ($\beta$) per 10-year increase in age, with 95% confidence intervals, from linear regression models including age and sex ($n = 28$; age range, 23.1–62.1 years). *q*BH: Benjamini–Hochberg-adjusted $p$ values. ihMTRinv denotes inverse ihMTR; MTRs denote single-offset magnetization transfer ratio; MTRsinv denotes the inverse formulation of MTRs; MTRd denotes dual-offset magnetization transfer ratio. All measures were calculated using the unsaturated reference signal and the definitions implemented in the ihMT processing pipeline. The final two rows represent additional composite regions. Subcortical gray matter comprised the bilateral thalamus, caudate, putamen, pallidum, hippocampus, amygdala, nucleus accumbens, and ventral diencephalon. Whole brain comprised the cerebrum, cerebellum, and brainstem, with cerebrospinal fluid excluded.

**Supplemental Table ST2:** Stability of parameter-specific cluster $\boldsymbol{v_{T1w,norm}}$solutions assessed using 1,000 participant-level bootstrap resamples.

| MRI biophysical parameter | Selected k | Mean silhouette coefficient | Mean ROI assignment recurrence (%) | Fixed-k ARI, median (95% bootstrap interval) |
| --- | --- | --- | --- | --- |
| SWS | 3 | 0.261 | 65.3 | 0.233 (−0.100–0.760) |
| φ | 2 | 0.326 | 79.6 | 0.321 (−0.132–1.000) |
| ADC | 3 | 0.315 | 75.6 | 0.458 (0.022–1.000) |
| ihMTR | 4 | 0.312 | 72.3 | 0.343 (−0.004–1.000) |
| $V_{T1w,norm}$ | 3 | 0.268 | 72.4 | 0.374 (0.026–0.818) |